\documentclass[11pt]{article}

\usepackage[letterpaper,margin=1in]{geometry}
\usepackage{amsmath,amssymb,amsthm,mathtools}
\usepackage{booktabs,array}
\usepackage{microtype}
\usepackage{setspace}
\usepackage{needspace}
\usepackage{enumitem}
\usepackage[round,authoryear]{natbib}
\usepackage[colorlinks=true,allcolors=blue]{hyperref}
\allowdisplaybreaks
\theoremstyle{plain}
\newtheorem{theorem}{Theorem}
\newtheorem{lemma}{Lemma}
\newtheorem{proposition}{Proposition}
\theoremstyle{definition}
\newtheorem{definition}{Definition}
\newtheorem{example}{Example}
\theoremstyle{remark}
\newtheorem{remark}{Remark}

\theoremstyle{plain}
\newtheorem*{nebelthmtwo}{Nebel's Theorem 2}
\newtheorem*{nebelthmthree}{Nebel's Theorem 3}
\newtheorem*{nebelthmfive}{Nebel's Theorem 5}

\newcommand{\R}{\mathbb{R}}

\newcommand{\NN}{\mathcal N}
\newcommand{\PP}{\mathcal P}
\newcommand{\DD}{\mathcal D}
\newcommand{\LL}{\mathcal L}
\newcommand{\UU}{\mathcal U}
\newcommand{\suc}{\mathrel{\succcurlyeq}}
\newcommand{\succp}{\mathrel{\succ}}
\newcommand{\ind}{\mathrel{\sim}}
\newcommand{\supp}{\operatorname{supp}}
\newcommand{\fs}{\R^{(\NN)}}

\title{On extensive measurement in social choice\thanks{%
We thank Toyotaka Sakai for helpful comments. This work was supported by JST SPRING Grant Number JPMJSP2123 (Doi) and JSPS KAKENHI Grant Number 24K16338 (Okamoto).}}

\author{%
Ryoga Doi\thanks{\protect\raggedright Graduate School of Economics, Keio University. Email: \texttt{doiryouga@keio.jp}.}
\and
Noriaki Okamoto\thanks{\protect\raggedright Department of Economics, Meiji Gakuin University. Email: \texttt{nokamoto@eco.meijigakuin.ac.jp}.}}

\date{\today}

\begin{document}

\maketitle

\begin{abstract}
We revisit three of Nebel's (2024) results on social choice under extensive measurement.  First, we show that, on the Extensive Domain, Ratio IIA and Monotonicity of the social ordering imply Arrow's IIA. This reduction gives an alternative proof of Nebel's Theorem 3, the strong-dictatorship characterization, which does not pass through welfarism.  Second, we strengthen Nebel's Theorem 2, the anonymity impossibility. For every population size of at least two, Anonymity and Ratio IIA are incompatible with Weak Pareto alone, without Pareto Indifference.  Third, in his main result, \citet[Theorem~5]{Nebel2024} claims that Weak Pareto, Extensive Social Preference, Interpersonal Ratio IIA, and Fixed-Population Anonymity jointly characterize classical utilitarianism in the variable-population model. We show, however, that Fixed-Population Anonymity is redundant because it follows from Interpersonal Ratio IIA alone. Furthermore, the four axioms characterize positively weighted utilitarianism. Hence, every positively weighted utilitarian rule with unequal weights provides a counterexample to Theorem~5. We then restore the characterization of classical utilitarianism by replacing Fixed-Population Anonymity with a pairwise anonymity condition.

\end{abstract}


\section{Introduction}\label{sec:intro}

\citet{Nebel2024} studies social choice when welfare is measured through concatenation of alternatives.  In this paper, we comment on three results of \citet{Nebel2024}.

First, we show that Ratio IIA and Monotonicity of the social ordering imply Arrow's IIA on the Extensive Domain (Theorem~\ref{thm:collapse}). Since the Extensive Domain is saturating, we can apply the theorem of \citet{Kalai1979} to obtain a dictator under Weak Pareto. We then show that, under Extensive Social Preference, the dictator is a strong dictator (Proposition~\ref{prop:strong}). We thus obtain a proof of Nebel's Theorem~3 without invoking welfarism.

Second, we show that no Arrovian social welfare function satisfies Anonymity, Ratio IIA, and Weak Pareto when there are at least two individuals (Theorem~\ref{thm:anonymity}).  Nebel's Theorem 2 assumes Strong Pareto, or assumes Weak Pareto and Pareto Indifference when the number of individuals is even.    As in Nebel's Theorem 2, we do not assume Extensive Social Preference.

Third, we show that the characterization of classical utilitarianism in Nebel's Theorem~5 does not hold as stated.  On the Interpersonal Extensive Domain, Interpersonal Ratio IIA implies Nebel's Fixed-Population Anonymity (Proposition~\ref{prop:redundancy}).  We also show that Interpersonal Ratio IIA, Weak Pareto, and Extensive Social Preference characterize positively weighted utilitarianism (Theorem~\ref{thm:weighted}).  Therefore, every positively weighted utilitarian rule with unequal weights is a counterexample (Proposition~\ref{prop:counter} and Example~\ref{ex:counter}).  Finally, we show that classical utilitarianism is characterized when Fixed-Population Anonymity is replaced by a stronger anonymity condition stated for pairs of alternatives (Theorem~\ref{thm:equal}).

In a companion paper \citep{DoiOkamotoSCW}, we study the rules that satisfy Ratio IIA and Extensive Social Preference without any Pareto condition.  The results of this comment do not depend on that paper.

\section{Arrovian social welfare functions}\label{sec:fixed}

\subsection{Preliminaries}\label{sec:fixed-prelim}

Unless otherwise stated, we follow the model and notation of \citet[Section 3]{Nebel2024}.  Let $N=\{1,\ldots,n\}$, with $n\ge2$, be the fixed population, and let $X$ be the set of alternatives, closed under an associative concatenation operation $\circ:X\times X\to X$.\footnote{$\circ$ is associative if $x\circ(y\circ z)=(x\circ y)\circ z$ for any $x,y,z\in X$. \citet[footnote 1]{Nebel2024} notes that associativity is a notational convenience, since Weak Associativity is imposed in any case.} There is a set $A\subset X$ of at least three atoms, an alternative being an \emph{atom} when it is not the concatenation of any two alternatives, and every alternative decomposes into finitely many atoms of $A$, uniquely up to the order of concatenation.

A binary relation $\suc$ on $X$ makes $(X,\suc,\circ)$ an \emph{extensive structure} when it satisfies the following five conditions \citep[Section 2]{Nebel2024}.  Throughout, $\succp$ and $\ind$ denote the asymmetric and symmetric parts of $\suc$, and each condition holds for any $x,y,z,w\in X$.
\begin{itemize}[topsep=4pt,itemsep=2pt]
\item \emph{Transitivity}: if $x\suc y$ and $y\suc z$, then $x\suc z$;
\item \emph{Completeness}: $x\suc y$ or $y\suc x$;
\item \emph{Weak Associativity}: $x\circ(y\circ z)\ind(x\circ y)\circ z$;
\item \emph{Monotonicity}: $x\suc y$ if and only if $x\circ z\suc y\circ z$, if and only if $z\circ x\suc z\circ y$;
\item \emph{Archimedean Axiom}: if $x\succp y$, then $mx\circ z\suc my\circ w$ for some natural number $m$.
\end{itemize}
Here $1x=x$ and $mx=(m-1)x\circ x$, so that $mx$ is the concatenation of $m$ copies of $x$.

An \emph{ordering} is a complete and transitive binary relation. An individual preference $R_i$ is an ordering on $X$ such that $(X,R_i,\circ)$ is an extensive structure.  Its strict and indifference parts are denoted by $P_i$ and $I_i$. By the representation theorem for extensive measurement \citep[Theorem 3.1]{Krantz1971}, an ordering $R_i$ on $X$ is an individual preference if and only if it can be represented by a function $U_i:X\to\R$ which is additive with respect to $\circ$.  That is, for any $x,y\in X$,
\begin{equation}\label{eq:representation}
 xR_iy\ \Longleftrightarrow\ U_i(x)\geq U_i(y),
 \qquad
 U_i(x\circ y)=U_i(x)+U_i(y).
\end{equation}
Any other such representation $U'_i$ satisfies $U'_i=kU_i$ for some $k>0$. Note that $U_i$ may take zero or negative values.  The \emph{Extensive Domain} $D$ is the set of all profiles $R=(R_i)_{i\in N}$ of individual preferences. A \emph{utility profile} is a map $U=(U_i)_{i\in N}$ whose components satisfy \eqref{eq:representation} for the components of some $R\in D$, and we then say that $U$ \emph{represents} $R$. Write $U(x)=(U_i(x))_{i\in N}$.  Every assignment $A\to\R^N$ of atom utilities extends additively to a utility profile (Nebel's Lemma 1).

An \emph{Arrovian social welfare function} $f$ assigns an ordering $\suc_R=f(R)$ on $X$ to every profile $R\in D$.  Its strict and indifference parts are denoted by $\succp_R$ and $\ind_R$.

For any $x\in X$ and $a\in A$, let $\mu_x(a)$ denote the number of times the atom $a$ occurs in $x$, as in the proof of Nebel's Lemma 1.  This number is well defined because the decomposition of $x$ into atoms is unique up to order.  Note that $\mu_{x\circ y}=\mu_x+\mu_y$ for any $x,y\in X$. For any $t\in\R^A$, let $\mu_x\cdot t=\sum_{a\in A}\mu_x(a)t(a)$, which is a finite sum.  By the additivity in \eqref{eq:representation}, every utility profile $U$ satisfies $U_i(x)=\mu_x\cdot t_i$ for any $x\in X$ and $i\in N$, where $t_i=U_i|_A$ is the restriction of $U_i$ to $A$.

\par\medskip\noindent\textbf{Ratio IIA.} For any $x,y\in X$ and $R,R'\in D$, if $R_i$ and $R'_i$ agree on the closure $\{x,y\}^\circ$ of $\{x,y\}$ under concatenation for every $i$, then $x\suc_Ry$ if and only if $x\suc_{R'}y$.

\par\medskip\noindent On the Extensive Domain, Ratio IIA is equivalent to its numerical form, by Nebel's Proposition~2.

\par\nobreak\noindent\textbf{Utility IIA.} For any $x,y\in X$, $R,R'\in D$, and utility profiles $U,U'$ representing $R,R'$, if $U(x)=U'(x)$ and $U(y)=U'(y)$, then $x\suc_Ry$ if and only if $x\suc_{R'}y$.

\par\medskip\noindent\textbf{Arrow's IIA.} For any $x,y\in X$ and $R,R'\in D$, if $R_i$ and $R'_i$ agree on $\{x,y\}$ for every $i$, then $x\suc_Ry$ if and only if $x\suc_{R'}y$.

\par\medskip\noindent\textbf{Extensive Social Preference.} For any $R\in D$, $(X,\suc_R,\circ)$ is an extensive structure.

\par\medskip\noindent Extensive Social Preference includes the following monotonicity requirement.

\par\nobreak\noindent\textbf{Monotonicity of the social ordering.} For any $x,y,z\in X$ and $R\in D$,
\[
 x\suc_Ry
 \quad\Longleftrightarrow\quad x\circ z\suc_Ry\circ z
 \quad\Longleftrightarrow\quad z\circ x\suc_Rz\circ y.
\]
Only the first equivalence is needed for Theorem~\ref{thm:collapse}.

\par\medskip\noindent\textbf{Weak Pareto.} For any $x,y\in X$ and $R\in D$, if $xP_iy$ for every $i\in N$, then $x\succp_Ry$.

\par\medskip\noindent\textbf{Strong Pareto.} For any $x,y\in X$ and $R\in D$, if $xR_iy$ for every $i\in N$, then $x\suc_Ry$.  If, in addition, $xP_jy$ for some $j\in N$, then $x\succp_Ry$.

\par\medskip\noindent\textbf{Semistrong Pareto.} For any $x,y\in X$ and $R\in D$, if $xR_iy$ for every $i\in N$, then $x\suc_Ry$.

\par\medskip\noindent\textbf{Pareto Indifference.} For any $x,y\in X$ and $R\in D$, if $xI_iy$ for every $i\in N$, then $x\ind_Ry$.

\par\medskip\noindent An individual $d\in N$ is a \emph{dictator} if, for any $x,y\in X$ and $R\in D$, $xP_dy$ implies $x\succp_Ry$.  An individual $d\in N$ is a \emph{strong dictator} if, for any $x,y\in X$ and $R\in D$, $x\suc_Ry$ if and only if $xR_dy$.

\par\medskip\noindent\textbf{Anonymity.} For any $R\in D$ and permutation $\pi:N\to N$,
\[
 f(R^\pi)=f(R)
\]
where $R^\pi=(R_{\pi(i)})_{i\in N}.$

\subsection{From Ratio IIA to Arrow's IIA}\label{sec:collapse}

In this subsection we also allow $n=1$.

The proof of the collapse uses a uniform version of the free-atom lemma of \citet[Lemma 2]{Nebel2024}.  The same atom must serve two different profiles.

\begin{lemma}\label{lem:freeatom}
Fix $x,y\in X$.  There is an atom $a=a(x,y)$ such that, for any utility profile $U$ and any $w\in\R^N$, there is a utility profile $W$ with
\[
 W(x)=U(x),\qquad W(y)=U(y),\qquad W(a)=w.
\]
\end{lemma}

\begin{proof}
Take any three distinct atoms $a_1,a_2,a_3\in A$. Consider the equations
\[
 \sum_{j=1}^3\mu_x(a_j)s_j=0,
 \qquad
 \sum_{j=1}^3\mu_y(a_j)s_j=0.
\]
These are two homogeneous linear equations in three unknowns, so they have a solution $(s_1,s_2,s_3)\ne(0,0,0)$. Take such a solution, and define $s^*:A\to\R$ by $s^*(a_j)=s_j$ for $j=1,2,3$ and $s^*(b)=0$ for every other atom $b$. Let $a$ be one of the atoms $a_1,a_2,a_3$ with $s^*(a)\ne0$. Then we have
\[
 \mu_x\cdot s^*=\mu_y\cdot s^*=0
 \qquad\text{and}\qquad s^*(a)\ne0.
\]
Note that $a$ and $s^*$ depend only on $x$ and $y$.

Take any utility profile $U$ and any $w\in\R^N$. For each $i\in N$, let $t_i=U_i|_A$ and $t'_i=t_i+\lambda_is^*$, where $\lambda_i=(w_i-t_i(a))/s^*(a)$. Then $t'_i(a)=w_i$. In addition, since $\mu_x\cdot s^*=\mu_y\cdot s^*=0$, we have $\mu_x\cdot t'_i=\mu_x\cdot t_i=U_i(x)$ and $\mu_y\cdot t'_i=\mu_y\cdot t_i=U_i(y)$. By Nebel's Lemma 1, there is a utility profile $W$ such that $W_i|_A=t'_i$ for every $i\in N$. Then $W(x)=U(x)$, $W(y)=U(y)$, and $W(a)=w$.
\end{proof}

\begin{theorem}\label{thm:collapse}
For any $n\ge1$, on the Extensive Domain, Ratio IIA and Monotonicity of the social ordering imply Arrow's IIA.
\end{theorem}

\begin{proof}
Suppose that an Arrovian social welfare function $f$ satisfies Ratio IIA and Monotonicity of the social ordering.  By Nebel's Proposition~2, $f$ satisfies Utility IIA.  Take any $x,y\in X$ and $R,R'\in D$ such that $R_i$ and $R'_i$ agree on $\{x,y\}$ for every $i\in N$.  We show that $x\suc_Ry$ if and only if $x\suc_{R'}y$. Choose utility profiles $U,U'$ representing $R,R'$.  For each $i\in N$ with $U_i(x)\ne U_i(y)$, rescale $U'_i$ positively so that $U_i(x)-U_i(y)=U'_i(x)-U'_i(y)$.  If that individual is indifferent, both differences are already zero. Then, let
\begin{equation}\label{eq:delta}
 \delta:=U(x)-U'(x)=U(y)-U'(y)\in\R^N.
\end{equation}
Let $a=a(x,y)$ be the atom of Lemma \ref{lem:freeatom}, and construct utility profiles $W,W'$ with
\[
\begin{array}{lll}
 W(x)=U(x),&W(y)=U(y),&W(a)=0,\\
 W'(x)=U'(x),&W'(y)=U'(y),&W'(a)=\delta.
\end{array}
\]
For any utility profile $V$, let $R^V$ denote the preference profile it represents. We write $\suc_V$ for $\suc_{R^V}$.  By Utility IIA, $x\suc_Ry$ if and only if $x\suc_Wy$, and $x\suc_{R'}y$ if and only if $x\suc_{W'}y$.  By Monotonicity, $x\suc_Wy$ if and only if $x\circ a\suc_Wy\circ a$, and likewise for $W'$.  By \eqref{eq:delta} and additivity,
\begin{align*}
    &W(x\circ a)=U(x)=U'(x)+\delta=W'(x\circ a), \text{ and} \\
    &W(y\circ a)=U(y)=U'(y)+\delta=W'(y\circ a).
\end{align*}
Therefore, by Utility IIA, $x\circ a\suc_Wy\circ a$ if and only if $x\circ a\suc_{W'}y\circ a$. Chaining the equivalences gives $x\suc_Ry$ if and only if $x\suc_{R'}y$.
\end{proof}

\begin{remark}\label{rem:example1}
Monotonicity of the social ordering cannot be dropped, and Nebel's Example 1 shows where it fails.  That two-person ordering, built on the social welfare orderings of \citet{NaumovaYanovskaya2001} and denoted by $\suc^*$ on $\R^2$, compares vectors of a common sign pattern by $\prod_i|u_i|^{\operatorname{sgn} u_i}$, with $0^0=1$, and vectors of different sign patterns by a fixed linear order of the sign patterns, in which $(+,0)$ precedes $(0,+)$.  Hence $(1,0)\succp^*(0,1)$, as noted by \citet[p.~1591]{Nebel2024}.  In addition, $(2,1)\ind^*(1,2)$ since both products are equal to $2$.  Take any three distinct atoms $x,y,z$.  By Nebel's Lemma 1, there is a utility profile $U$ such that $U(x)=(1,0)$, $U(y)=(0,1)$, and $U(z)=(1,1)$.  Let $R$ be the profile represented by $U$.  Then $U(x\circ z)=(2,1)$ and $U(y\circ z)=(1,2)$.  Therefore $x\succp_Ry$ and $x\circ z\ind_Ry\circ z$, which violates Monotonicity of the social ordering.  Note that this rule satisfies Ratio IIA and Strong Pareto, and it is not dictatorial.  Hence it also violates Arrow's IIA on the Extensive Domain.
\end{remark}

\subsection{An alternative proof of Nebel's Theorem 3}\label{sec:short}

\begin{nebelthmthree}
On the Extensive Domain, $f$ satisfies Ratio IIA, Weak Pareto, and Extensive Social Preference if and only if $f$ is strongly dictatorial.
\end{nebelthmthree}

\citet[pp.~1585--1586]{Nebel2024} notes that the Extensive Domain is a saturating preference domain and cites \citet[Theorem 6]{LeBretonWeymark2011} for the Arrovian impossibility theorem on such domains.\footnote{A pair is nontrivial if each individual can rank its alternatives in more than one way. A preference domain is saturating if it has at least two nontrivial pairs and any two can be joined by a finite sequence of pairs in which successive pairs together form a triple admitting every profile of weak orderings.  The utility domain associated with $D$ is not saturating \citep[p.~1589, footnote 4]{Nebel2024}, but the theorem concerns preference domains.} By this theorem and Theorem~\ref{thm:collapse}, if $f$ satisfies Ratio IIA, Monotonicity of the social ordering, and Weak Pareto, then $f$ has a dictator.  By definition, the social ordering follows the dictator's strict preferences, but it need not be indifferent when the dictator is indifferent.

\begin{proposition}\label{prop:strong}
Suppose $f$ satisfies Ratio IIA and Extensive Social Preference on the Extensive Domain.  If $f$ has a dictator $d$, then $d$ is a strong dictator.
\end{proposition}

\begin{proof}
By Theorem~\ref{thm:collapse}, $f$ satisfies Arrow's IIA.  Fix a profile $R$ and let $U_d$ represent $R_d$.  By Extensive Social Preference and the representation theorem, there is $V_R:X\to\R$ that satisfies \eqref{eq:representation} with $\suc_R$ in place of $R_i$.  Since $d$ is a dictator, $U_d(x)>U_d(y)$ implies $V_R(x)>V_R(y)$. Note that $U_d$ is identically zero if and only if $d$ is indifferent between all alternatives, since $U_d(x\circ x)=2U_d(x)$.

\emph{Step 1: The social ordering coincides with $R_d$ when $U_d$ is not identically zero.}  Suppose $U_d$ is not identically zero and take any $p,q\in X$ with $U_d(p)=U_d(q)$.  Choose $x_0,y_0\in X$ with $U_d(x_0)>U_d(y_0)$.  For every positive integer $m$, the additivity of $U_d$ implies $U_d(x_0\circ mp)>U_d(y_0\circ mq)$ and $U_d(x_0\circ mq)>U_d(y_0\circ mp)$.  Since $d$ is a dictator and $V_R$ is additive, we have
\[
 m\bigl(V_R(p)-V_R(q)\bigr)>V_R(y_0)-V_R(x_0)
 \quad\text{and}\quad
 m\bigl(V_R(q)-V_R(p)\bigr)>V_R(y_0)-V_R(x_0).
\]
Both inequalities hold for every $m$ only if $V_R(p)=V_R(q)$.  Since $d$ is a dictator, this shows that the social ordering coincides with $R_d$ whenever $U_d$ is not identically zero.

\emph{Step 2: The social ordering coincides with $R_d$ when $U_d$ is identically zero.} Suppose $U_d$ is identically zero.  Fix any $x,y\in X$. By Lemma~\ref{lem:freeatom}, there is an additive utility function $U'_d$ such that $U'_d(x)=U'_d(y)=0$ and $U'_d(a)=1$ for some atom $a$. Consider a profile that replaces $R_d$ by the ordering represented by $U'_d$, leaving the other individuals' preferences unchanged. Since $U'_d$ is not identically zero, Step 1 implies that society is indifferent between $x$ and $y$ at the new profile. Since every individual's ranking of $x$ and $y$ is unchanged, Arrow's IIA implies social indifference between $x$ and $y$ at $R$ as well. Since $x,y$ were arbitrary, society is indifferent between all alternatives.
\end{proof}

\begin{proof}[Proof of Nebel's Theorem 3]
A strong dictatorship satisfies the three axioms.  Conversely, Theorem \ref{thm:collapse} yields Arrow's IIA, the theorem on saturating preference domains (\citealp[Theorem 1]{Kalai1979}; \citealp[Theorem 6]{LeBretonWeymark2011}) yields a dictator, and Proposition \ref{prop:strong} makes the dictator strong.
\end{proof}

Nebel's proof instead derives Semistrong Pareto and Pareto Indifference (Nebel's Lemma 4), and hence Welfarism (Nebel's Theorem 1). Under Welfarism, one ordering of utility vectors determines the social ranking of alternatives at every profile.  By Nebel's Lemma 5, Extensive Social Preference implies that this ordering has an additive representation.  By Nebel's Lemma 6, Semistrong Pareto implies that the ordering is weighted utilitarian with nonnegative weights.  Finally, Weak Pareto and Intrapersonal Ratio-Scale Invariance imply that exactly one weight is positive, as in \citet{TsuiWeymark1997} and \citet{Nebel2023}. An ordering on $\R^N$ satisfies Intrapersonal Ratio-Scale Invariance if, for any $u,v\in\R^N$ and any positive numbers $k_1,\ldots,k_n$, it ranks $u$ at least as high as $v$ if and only if it ranks $(k_1u_1,\ldots,k_nu_n)$ at least as high as $(k_1v_1,\ldots,k_nv_n)$. In contrast, our proof does not use Welfarism, and it uses an additive representation of the social ordering only in Proposition~\ref{prop:strong}.

\subsection{Anonymity with Weak Pareto alone}\label{sec:anonymity}

\begin{nebelthmtwo}
There is no Arrovian social welfare function on the Extensive Domain satisfying Anonymity, Ratio IIA, and Strong Pareto.  When $n$ is even, there is none satisfying Anonymity, Ratio IIA, Weak Pareto, and Pareto Indifference.
\end{nebelthmtwo}

We strengthen both parts of Nebel's Theorem~2. In the first part, we replace Strong Pareto with Weak Pareto. In the second, we drop Pareto Indifference and allow both odd and even population sizes.

\begin{theorem}\label{thm:anonymity}
For any $n\ge2$, no Arrovian social welfare function on the Extensive Domain satisfies Anonymity, Ratio IIA, and Weak Pareto.
\end{theorem}

We cannot drop Weak Pareto from Theorem~\ref{thm:anonymity}. Any social welfare function that assigns the same social ordering to every profile satisfies both Anonymity and Ratio IIA.

\citet{TsuiWeymark1997} show that every continuous social welfare ordering on $\R^N$ satisfying Weak Pareto and Intrapersonal Ratio-Scale Invariance is strongly dictatorial \citep[see also][]{Nebel2023}. For $n\ge2$, a strongly dictatorial ordering cannot be anonymous. We prove Theorem~\ref{thm:anonymity} for Arrovian social welfare functions without requiring continuity or Pareto Indifference.

Take any three distinct atoms $a,b,c$ and define
\[
 x_t=a\circ(tb)\circ(t^2c)\quad(t=1,\ldots,7),
 \qquad Y=\{x_1,\ldots,x_7\}.
\]
Each $x_t$ contains exactly $t$ copies of $b$. Since the decomposition into atoms is unique up to order, the seven alternatives are distinct.

\begin{lemma}\label{lem:three-realization}
For any distinct $x,y,z\in Y$ and any $u,v,w\in\R^N$, there is a utility profile $U$ such that $U(x)=u$, $U(y)=v$, and $U(z)=w$.
\end{lemma}

\begin{proof}
Take any distinct indices $r,s,t\in\{1,\ldots,7\}$ and any vectors $u,v,w\in\R^N$. We construct a utility profile $U$ such that $U(x_r)=u$, $U(x_s)=v$, and $U(x_t)=w$. For each $i\in N$, consider the system
\[
\begin{pmatrix}
1&r&r^2\\
1&s&s^2\\
1&t&t^2
\end{pmatrix}
\begin{pmatrix}
\alpha_i\\
\beta_i\\
\gamma_i
\end{pmatrix}
=
\begin{pmatrix}
u_i\\
v_i\\
w_i
\end{pmatrix}.
\]
The coefficient matrix has determinant $(s-r)(t-r)(t-s)\neq0$, so this system has a unique solution. Assign utilities $\alpha_i,\beta_i,\gamma_i$ to $a,b,c$, respectively, and zero to every other atom. By Nebel's Lemma 1, these assignments extend additively to a utility profile $U$. Then the defining equations give $U(x_r)=u$, $U(x_s)=v$, and $U(x_t)=w$, as required.
\end{proof}

For the rest of this subsection, suppose that $f$ satisfies Ratio IIA and Anonymity. Take any distinct $x,y\in Y$ and any $u,v\in\R^N$. By Lemma~\ref{lem:three-realization}, we can choose a utility profile $U$ with $U(x)=u$ and $U(y)=v$. Let $R$ be the profile represented by $U$. We write
\[
 x[u]\suc y[v] \quad\Longleftrightarrow\quad x\suc_R y,
 \qquad
 x[u]\succp y[v] \quad\Longleftrightarrow\quad x\succp_R y.
\]
By Utility IIA, society ranks $x$ and $y$ in the same way whenever we assign $u$ to $x$ and $v$ to $y$, regardless of the utilities we assign to other alternatives.

Now take any three distinct $x,y,z\in Y$ and any $u,v,w\in\R^N$. By Lemma~\ref{lem:three-realization}, we can assign $u,v,w$ to $x,y,z$, respectively, at a single profile. By transitivity of social preferences at that profile, we have
\begin{equation}\label{eq:triple-transitivity}
 x[u]\suc y[v],\quad y[v]\suc z[w]
 \quad\Longrightarrow\quad x[u]\suc z[w].
\end{equation}
If either of the two comparisons on the left is strict, society strictly prefers $x$ to $z$ at that profile, so $x[u]\succp z[w]$.

We call a map $T:\R^N\to\R^N$ a \emph{rescaled permutation} if we can choose a permutation $\pi$ of $N$ and positive numbers $k_1,\ldots,k_n$ such that, for any $u\in\R^N$,
\[
 (Tu)_i=k_i u_{\pi(i)}\qquad(i\in N).
\]
For any rescaled permutation $T$, any distinct $x,y\in Y$, and any $u,v\in\R^N$, we have
\begin{equation}\label{eq:pair-invariance}
 x[u]\suc y[v]\quad\Longleftrightarrow\quad x[Tu]\suc y[Tv].
\end{equation}
To see why, choose $U$ with $U(x)=u$ and $U(y)=v$, and let $R$ be the profile represented by $U$. Set $U'_i=k_iU_{\pi(i)}$ for each $i\in N$. Then $U'(x)=Tu$ and $U'(y)=Tv$. Since multiplying an individual's utility function by a positive constant preserves that individual's preferences, $U'$ represents $R^\pi$. By Anonymity, $f(R^\pi)=f(R)$. Applying \eqref{eq:pair-invariance} to $(x,y)$ and $(y,x)$, we also have $x[u]\succp y[v]$ if and only if $x[Tu]\succp y[Tv]$.

\begin{lemma}\label{lem:exchange}
Let $p,q\in\R^N$ and let $T$ be a rescaled permutation with $Tp=q$ and $Tq=p$. Define a relation $B$ on $Y$ by setting $xBx$ for every $x\in Y$ and, for any distinct $x,y\in Y$,
\[
 xBy \quad\Longleftrightarrow\quad x[p]\suc y[p].
\]
Then $B$ is an ordering. For any distinct $x,y\in Y$, we also have
\[
 xBy \quad\Longleftrightarrow\quad x[q]\suc y[q].
\]
For any three distinct $x,y,z\in Y$,
\begin{equation}\label{eq:exchange-bound}
 xBy \text{ and } yBz \quad\Longrightarrow\quad x[p]\suc z[q].
\end{equation}
\end{lemma}
\begin{proof}
Since society ranks every pair of alternatives at each profile, $B$ is complete. To verify transitivity for three distinct alternatives, set $u=v=w=p$ in \eqref{eq:triple-transitivity}. If two alternatives coincide, we need only the fact that $xBx$ for every $x\in Y$. Finally, by \eqref{eq:pair-invariance} with $u=v=p$ and $Tp=q$, we have $x[p]\suc y[p]$ if and only if $x[q]\suc y[q]$ for any distinct $x,y\in Y$.

To prove \eqref{eq:exchange-bound}, take any three distinct $x,y,z\in Y$ with $xBy$ and $yBz$. Suppose, to the contrary, that $z[q]\succp x[p]$. By \eqref{eq:pair-invariance}, we also have $z[p]\succp x[q]$. Since $x[q]\suc y[q]$ and $y[q]\suc z[q]$, we have
\[
 z[p]\succp x[q]\suc y[q]
 \qquad\text{and}\qquad
 y[q]\suc z[q]\succp x[p].
\]
By \eqref{eq:triple-transitivity}, we have $z[p]\succp y[q]$ and $y[q]\succp x[p]$. Applying \eqref{eq:triple-transitivity} again, we obtain $z[p]\succp x[p]$. But $xBz$ by transitivity of $B$, so $x[p]\suc z[p]$, a contradiction.
\end{proof}

We now prove Theorem~\ref{thm:anonymity}.
\begin{proof}
Suppose that $f$ satisfies Anonymity, Ratio IIA, and Weak Pareto. Consider the four utility vectors
\[
\begin{aligned}
 u^1&=(1,-2,\ldots,-n),&
 u^2&=(-1,-2,\ldots,-(n-1),n),\\
 u^3&=(n,-(n-1),\ldots,-2,-1),&
 u^4&=(n,-1,-2,\ldots,-(n-1)).
\end{aligned}
\]
Every individual has higher utility in $u^4$ than in $u^1$. We will show that society weakly prefers an alternative with utility vector $u^1$ to one with utility vector $u^4$.

For any $z\in\R^N$, define $T_1$ by
\[
 (T_1z)_1=z_n/n,\qquad (T_1z)_n=nz_1,\qquad
 (T_1z)_i=z_i\quad(2\le i<n).
\]
To define $T_2z$, reverse the order of all coordinates of $z$. To define $T_3z$, keep the first coordinate of $z$ fixed and reverse the order of the remaining coordinates. For $k=1,2,3$, we have $T_ku^k=u^{k+1}$ and $T_ku^{k+1}=u^k$.

Define $B$ as in Lemma~\ref{lem:exchange} with $p=u^1$ and $q=u^2$. By applying Lemma~\ref{lem:exchange} successively to the pairs $(u^1,u^2)$, $(u^2,u^3)$, and $(u^3,u^4)$, we see that for any distinct $x,y\in Y$ and any $k\in\{1,2,3,4\}$,
\[
 xBy \quad\Longleftrightarrow\quad x[u^k]\suc y[u^k].
\]
List the seven alternatives in $Y$ as $y_1,\ldots,y_7$ so that $y_1 B y_2 B \cdots B y_7$, breaking ties arbitrarily. Apply \eqref{eq:exchange-bound} to $(y_1,y_2,y_3)$, $(y_3,y_4,y_5)$, and $(y_5,y_6,y_7)$ with $T_1,T_2,T_3$, respectively. We obtain
\[
 y_1[u^1]\suc y_3[u^2],\qquad
 y_3[u^2]\suc y_5[u^3],\qquad
 y_5[u^3]\suc y_7[u^4].
\]
Applying \eqref{eq:triple-transitivity} first to $(y_1,y_3,y_5)$ and then to $(y_1,y_5,y_7)$, we conclude that $y_1[u^1]\suc y_7[u^4]$. But $u^4_1-u^1_1=n-1>0$ and $u^4_i-u^1_i=1$ for $2\le i\le n$. By Weak Pareto, society must strictly prefer $y_7$ to $y_1$ at any profile where their utility vectors are $u^4$ and $u^1$, respectively. Thus $y_7[u^4]\succp y_1[u^1]$, a contradiction.
\end{proof}

\section{\texorpdfstring{Generalized variable-population\\social welfare functions}{Generalized variable-population social welfare functions}}\label{sec:variable}

\subsection{Domain and axioms}\label{sec:var-model}

Unless otherwise stated, we follow the model and notation of \citet[Section 4]{Nebel2024}.  Let $\NN=\{1,2,\ldots\}$ be the set of possible individuals and $\PP$ its finite, nonempty subsets.  Each alternative $x\in X$ has a population $N(x)\in\PP$.  Write $X^N=\{x\in X:N(x)=N\}$.  Concatenation $\circ:X\times X \to X$ satisfies $N(x\circ y)=N(x)\cup N(y)$.  A life is a pair $(x,i)$ with $i\in N(x)$, and $\LL$ is the set of lives.  An interpersonal profile $R$ is an ordering on $\LL$, with indifference part $I$.

For each $i\in\NN$, let $A_i$ be the set of atoms with population $\{i\}$, which Nebel denotes by $A^{\{i\}}$.  Each $A_i$ contains at least three atoms, and the set of all atoms is $A:=\bigcup_{i\in\NN}A_i$.  As in Section~\ref{sec:fixed-prelim}, $X$ is closed under $\circ$, $\circ$ is associative, and every alternative decomposes into finitely many atoms, uniquely up to the order of concatenation.  We define $\mu_x(a)$ as in Section~\ref{sec:fixed-prelim}.  Alternatives are \emph{nonoverlapping} if no atom occurs in more than one of them. We use the Interpersonal Extensive Domain $\DD$, consisting exactly of the profiles $R$ satisfying the following conditions.
\begin{enumerate}[label=(\roman*)]
\item \emph{Matching.} Any two lives $(x,i),(y,j)$ can be matched by lives $(x',k),(y',k)$ of one individual, so that $(x',k)I(x,i)$ and $(y',k)I(y,j)$. Whenever $i=j$, every such match also satisfies $(x\circ y,i)I(x'\circ y',k)$.
\item \emph{Irrelevance of Nonexistence.} If $i\in N(x)\setminus N(y)$, then $(x\circ y,i)I(x,i)$.
\item \emph{Extensive welfare measurement.} There exists an operation $\oplus:\LL\times\LL\to\LL$ such that $(\LL,R,\oplus)$ is extensive and, for any $(x,i), (y,j)\in \LL$, there exist $(x',k), (y',k)\in \LL$ satisfying
\[
 (x',k)I(x,i),\qquad
 (y',k)I(y,j),\qquad
 (x,i)\oplus(y,j)=(x'\circ y',k).
\]
\end{enumerate}
For each $R\in\DD$, fix an arbitrary operation satisfying (iii) and denote it by $\oplus_R$. By Nebel's Proposition~1, each $R\in\DD$ can be represented by a function $U:\LL \to \R$ which is additive with respect to $\oplus_R$. Any other such representation $U'$ satisfies $U'=kU$ for some $k>0$. Let $\UU_R$ be the set of all such representations. That is, for any $R\in\DD$, any $U\in \UU_R$ and any lives $\ell,\ell'\in\LL$,
\[
 \ell R\ell'\quad\Longleftrightarrow\quad U(\ell)\geq U(\ell'),
 \qquad
 U(\ell\oplus_R\ell')=U(\ell)+U(\ell').
\]
We write $U(x,i)$ for $U((x,i))$. Note that, for any $R\in\DD$, $U\in\UU_R$, $x,y\in X$, and $i\in N(x)\cap N(y)$, we have
\begin{equation}\label{eq:individual-additivity}
 U(x\circ y,i)=U\bigl((x,i)\oplus_R(y,i)\bigr)=U(x,i)+U(y,i)
\end{equation}
by Matching and the definition of $\oplus_R$.

A \emph{generalized social welfare function} $f$ assigns an ordering $\suc_R=f(R)$ on $X$ to every interpersonal profile $R\in\DD$. As before, $\succp_R$ and $\ind_R$ denote its strict and indifference parts. For any $R\in\DD$ and $U\in\UU_R$, the \emph{welfare distribution} of $x$ is the function on $N(x)$ that assigns $U(x,i)$ to each $i\in N(x)$. Its zero extension $\bar U(x)\in\R^{\NN}$ is given by
\[
 \bar U_i(x)=
 \begin{cases}
 U(x,i) & \text{if } i\in N(x),\\
 0 & \text{if } i\in\NN\setminus N(x).
 \end{cases}
\]

\begin{lemma}\label{lem:atoms}
For any $R\in\DD$ and $U\in\UU_R$,
\begin{equation}\label{eq:atoms}
 U(x,i)=\sum_{a\in A_i}\mu_x(a)U(a,i)
 \qquad\text{for any }(x,i)\in\LL,
\end{equation}
and
\begin{equation}\label{eq:zeroadd}
 \bar U(x\circ y)=\bar U(x)+\bar U(y)
 \qquad\text{for any }x,y\in X.
\end{equation}
\end{lemma}

\begin{proof}
Take any $R\in\DD$ and $U\in\UU_R$.

First, we show \eqref{eq:atoms}. Take any $(x,i)\in\LL$. Let $a_1,\dots,a_m\in A$ be such that $x=a_1\circ\cdots\circ a_m.$ If $a_1\in A_i$, then $U(x\circ a_1,i)=U(x,i)+U(a_1,i)$ by \eqref{eq:individual-additivity}. Otherwise, by Irrelevance of Nonexistence, $U(x\circ a_1,i)=U(x,i)$. By repeating this argument, $U(x\circ a_1\circ \cdots \circ a_m,i)=U(x,i)+\sum_{a\in A_i}\mu_x(a)U(a,i)$. In addition, by the associativity of $\circ$ and \eqref{eq:individual-additivity}, $U(x\circ a_1\circ \cdots \circ a_m,i)=U(x\circ x,i)=2U(x,i)$. Therefore $U(x,i)=\sum_{a\in A_i}\mu_x(a)U(a,i)$.

To prove \eqref{eq:zeroadd}, we show that, for any $x,y\in X$ and $i\in \NN$, $\bar{U}_i(x\circ y)=\bar{U}_i(x)+\bar{U}_i(y)$. The definition of $\bar{U}_i$ and \eqref{eq:atoms} imply that $\bar{U}_i(x\circ y)=\sum_{a\in A_i}\mu_{x\circ y}(a)U(a,i) =\sum_{a\in A_i}\bigl(\mu_x(a)+\mu_y(a)\bigr)U(a,i) = \bar U_i(x)+\bar U_i(y)$.
\end{proof}
We restate Nebel's Lemmas 7--9 on the richness of the domain in a single lemma.

\begin{lemma}\label{lem:richness}
\mbox{}
\begin{enumerate}[label=(\alph*)]
\item For any finite set $B$ of atoms and any $g:B\to\R$, there are $R\in\DD$ and $U\in\UU_R$ such that $U(a,i)=g(a)$ for every $i\in\NN$ and $a\in B\cap A_i$ (Nebel's Lemma 7).  Hence, for any nonoverlapping alternatives $x,y,z$, each consisting of one atom of each member of its population, and any $u\in\R^{N(x)}$, $v\in\R^{N(y)}$, and $w\in\R^{N(z)}$, there are $R\in\DD$ and $U\in\UU_R$ such that $U(x,i)=u_i$ for every $i\in N(x)$, $U(y,i)=v_i$ for every $i\in N(y)$, and $U(z,i)=w_i$ for every $i\in N(z)$ (Nebel's Lemma 8).
\item For any $R\in\DD$, $U\in\UU_R$, $x,y\in X$, $O\in\PP$, and $w\in\R^O$, there are $R'\in\DD$, $U'\in\UU_{R'}$, and an alternative $z\in X^O$ consisting of one atom of each member of $O$ such that $U'(x,i)=U(x,i)$ for every $i\in N(x)$, $U'(y,i)=U(y,i)$ for every $i\in N(y)$, and $U'(z,i)=w_i$ for every $i\in O$ (Nebel's Lemma 9).
\end{enumerate}
\end{lemma}

\begin{proof}
We prove the first claim in (a).  Take any finite set $B$ of atoms and any $g:B\to\R$.  Let $H$ be the set of all finite sums of elements of $g(B)\cup\{0\}$, where repetitions are allowed.  Note that $H$ is countable. Since $B$ is finite, there are infinitely many $k\in\NN$ such that $A_k\cap B=\emptyset$.  Therefore, for each $(s,t)\in H^2$, we can take $k(s,t)\in\NN$ such that $A_{k(s,t)}\cap B=\emptyset$, and $k(s,t)\ne k(s',t')$ whenever $(s,t)\ne(s',t')$.  For each $(s,t)\in H^2$, take any two distinct atoms $a_{s,t},b_{s,t}\in A_{k(s,t)}$.  Define $h:A\to\R$ as follows.  For each $a\in B$, let $h(a)=g(a)$.  For each $(s,t)\in H^2$, let $h(a_{s,t})=s$ and $h(b_{s,t})=t$.  For every other atom $a$, let $h(a)=0$.  For each $(x,i)\in\LL$, let
\[
 U(x,i)=\sum_{a\in A_i}\mu_x(a)h(a).
\]
Let $R$ be the ordering on $\LL$ represented by $U$.  Then $U(a,i)=h(a)$ for every $i\in\NN$ and $a\in A_i$.  In particular, $U(a,i)=g(a)$ for every $i\in\NN$ and $a\in B\cap A_i$.

Every atom has a value in $H$, and $H$ is closed under addition, so every life has a value in $H$.  Take any two lives with values $s$ and $t$.  The individual assigned to $(s,t)$ has atoms with values $s$ and $t$, so the two lives can be matched by lives of this individual.  By the definition of $U$, if lives $(x',k)$ and $(y',k)$ of one individual have values $s$ and $t$, then $(x'\circ y',k)$ has value $s+t$.  Hence Matching holds, and $U$ is additive with respect to an operation $\oplus$ as in condition (iii).  Irrelevance of Nonexistence also follows from the definition of $U$, because an alternative $y$ with $i\notin N(y)$ contains no atom of $A_i$.  Therefore $R\in\DD$.
\end{proof}

\citet[Proposition~5]{Nebel2024} shows that on $\DD$, Interpersonal Ratio IIA is equivalent to Generalized Utility IIA.

\par\nobreak\noindent\textbf{Generalized Utility IIA.} For any $R,R'\in\DD$, $U\in\UU_R$, $U'\in\UU_{R'}$, and $x,y\in X$, if $U(x,i)=U'(x,i)$ for every $i\in N(x)$ and $U(y,j)=U'(y,j)$ for every $j\in N(y)$, then $x\suc_R y$ if and only if $x\suc_{R'}y$.

\par\medskip\noindent\textbf{Weak Pareto.} For any $R\in\DD$, $U\in\UU_R$, $N\in\PP$, and $x,y\in X^N$, if $U(x,i)>U(y,i)$ for every $i\in N$, then $x\succp_R y$.
\par\medskip\noindent\textbf{Extensive Social Preference.} For any $R\in\DD$, $(X,\suc_R,\circ)$ is an extensive structure. Equivalently, $\suc_R$ has an additive real-valued representation $V_R:X\to\R$.

\par\medskip\noindent \citet[Proposition~7]{Nebel2024} shows that Fixed-Population Anonymity is equivalent to Fixed-Population Utility Anonymity. We add ``global'' to distinguish this condition from the pairwise condition in Section~\ref{sec:repair}.

\par\nobreak\noindent\textbf{Global Fixed-Population Utility Anonymity.} For any $N\in\PP$, $R,R'\in\DD$, $U\in\UU_R$, and $U'\in\UU_{R'}$, if there exists a permutation $\sigma:N\to N$ such that
\begin{equation}\label{eq:global}
 U(z,i)=U'(z,\sigma(i))
 \quad\text{for every }z\in X^N\text{ and }i\in N,
\end{equation}
then, for any $x,y\in X^N$, $x\suc_R y$ if and only if $x\suc_{R'}y$.

\par\medskip\noindent We say that a rule is \emph{classical utilitarian} if for any $R\in \DD$, $U\in\UU_R$, and $x,y\in X$, $x\suc_R y$ if and only if $\sum_{i\in N(x)}U(x,i)\geq\sum_{j\in N(y)}U(y,j)$. On this domain, this formulation is equivalent to Nebel's qualitative definition.

\Needspace{6\baselineskip}

\begin{nebelthmfive}
On the Interpersonal Extensive Domain, Interpersonal Ratio IIA, Weak Pareto, Fixed-Population Anonymity, and Extensive Social Preference hold if and only if the rule is classical utilitarian.
\end{nebelthmfive}

\subsection{Independence implies global anonymity}\label{sec:redundancy}

\begin{proposition}\label{prop:redundancy}
On $\DD$, any generalized social welfare function that satisfies Interpersonal Ratio IIA also satisfies Global Fixed-Population Utility Anonymity and hence Nebel's Fixed-Population Anonymity.
\end{proposition}
\begin{proof}
Suppose $f$ satisfies Interpersonal Ratio IIA. By \citet[Proposition~5]{Nebel2024}, $f$ satisfies Generalized Utility IIA. Take any $N\in\PP$, $R,R'\in\DD$, $U\in\UU_R$, and $U'\in\UU_{R'}$. Suppose a permutation $\sigma:N\to N$ satisfies \eqref{eq:global}. Fix any $z\in X^N$. We show that $U(z,i)=U'(z,i)$ for every $i\in N$.

If $\sigma(i)=i$, we have $U(z,i)=U'(z,i)$ by \eqref{eq:global}. Now take any $i\in N$ with $j=\sigma(i)\ne i$ and any $a\in A_i$. Since $z$ and $z\circ a$ both belong to $X^N$, we can apply \eqref{eq:global} to both alternatives. By \eqref{eq:individual-additivity},
\[
 U(a,i)=U(z\circ a,i)-U(z,i)=U'(z\circ a,j)-U'(z,j)=0.
\]
The last equality holds by Irrelevance of Nonexistence because $j$ does not exist in $a$. By \eqref{eq:atoms}, $U(z,i)=0$ whenever $\sigma(i)\ne i$. For any such $i$, let $h=\sigma^{-1}(i)$. Since $\sigma(h)=i\ne h$, we also have $U'(z,i)=U(z,h)=0$ by \eqref{eq:global}.

Thus $U(z,i)=U'(z,i)$ for every $z\in X^N$ and $i\in N$. By Generalized Utility IIA, society ranks any $x,y\in X^N$ in the same way at $R$ and $R'$.
\end{proof}

\begin{definition}\label{def:weighted}
A generalized social welfare function $f$ is \emph{positively weighted utilitarian} if there exists a sequence of positive weights $(c_i)_{i\in\NN}$, independent of the profile and the population, such that, for any $R\in\DD$, $U\in\UU_R$, and $x,y\in X$,
\begin{equation}\label{eq:weighted}
 x\suc_R y
 \quad\Longleftrightarrow\quad
 \sum_{i\in N(x)}c_iU(x,i)\geq\sum_{j\in N(y)}c_jU(y,j).
\end{equation}
\end{definition}

\begin{proposition}\label{prop:counter}
Every positively weighted utilitarian rule satisfies Interpersonal Ratio IIA, Weak Pareto, Extensive Social Preference, and Nebel's Fixed-Population Anonymity.
\end{proposition}

\begin{proof}
Take any positively weighted utilitarian rule $f$ with weights $(c_i)_{i\in\NN}$.

Take any $R,R'\in\DD$, $U\in\UU_R$, $U'\in\UU_{R'}$, and $x,y\in X$. If $U$ and $U'$ agree on the utility of every $i\in N(x)$ at $x$ and every $j\in N(y)$ at $y$, both sums in \eqref{eq:weighted} are unchanged. Thus $f$ satisfies Generalized Utility IIA and, by \citet[Proposition~5]{Nebel2024}, Interpersonal Ratio IIA. Since all weights are positive, $f$ satisfies Weak Pareto.

To verify Extensive Social Preference, take any $R\in\DD$ and $U\in\UU_R$. By \eqref{eq:weighted}, we can represent $\suc_R$ by $V_R(x)=\sum_{i\in N(x)}c_iU(x,i)$. For any $x,y\in X$, by \eqref{eq:zeroadd},
    \begin{align*}
        V_R(x\circ y)
        &=\sum_{i\in N(x)\cup N(y)}c_iU(x\circ y,i)\\
        &=\sum_{i\in N(x)\cup N(y)}c_i\bar U_i(x\circ y)\\
        &=\sum_{i\in N(x)\cup N(y)} c_i\bigl(\bar U_i(x)+\bar U_i(y)\bigr)\\
        &=\sum_{i\in N(x)}c_iU(x,i) +\sum_{i\in N(y)}c_iU(y,i)\\
        &=V_R(x)+V_R(y).
    \end{align*}

Finally, since $f$ satisfies Interpersonal Ratio IIA, Proposition~\ref{prop:redundancy} implies that $f$ satisfies Nebel's Fixed-Population Anonymity.
\end{proof}

\begin{example}\label{ex:counter}
For each $i$, choose distinct atoms $p_i,z_i,m_i\in A_i$.  Assign the values $1$, $0$, and $-1$ to them, respectively, and zero to all other atoms.  Define $U$ by the right-hand side of \eqref{eq:atoms}, and let $R$ be the ordering of lives represented by $U$.  Then $R\in\DD$.  Indeed, every life has an integer value, and every individual has a life with any given integer value, so any two lives can be matched by lives of one individual.  The remaining conditions follow as in the proof of Lemma~\ref{lem:richness}(a).

Let $f$ be the positively weighted utilitarian rule with $c_1=2$ and $c_i=1$ for $i\geq2$.  The alternatives $x=p_1\circ z_2$ and $y=z_1\circ p_2$ have welfare distributions $(1,0)$ and $(0,1)$.  They are indifferent under classical utilitarianism, but \eqref{eq:weighted} implies $x\succp_R y$.  By Proposition~\ref{prop:counter}, $f$ satisfies all axioms of Nebel's Theorem 5.  Hence these axioms do not imply classical utilitarianism.
\end{example}

The gap in Nebel's proof is in the necessity part of Nebel's Lemma 12 \citep[p.~1611]{Nebel2024}.  For two welfare distributions related by a permutation, there need not be two profiles in $\DD$ whose representations satisfy \eqref{eq:global} for every alternative in $X^N$. Indeed, the proof of Proposition~\ref{prop:redundancy} shows that, if a permutation $\sigma$ satisfies \eqref{eq:global}, then every individual $i$ with $\sigma(i)\ne i$ has welfare zero in every alternative.

\subsection{Positively weighted utilitarianism}\label{sec:weighted}

\begin{theorem}\label{thm:weighted}
On $\DD$, a generalized social welfare function satisfies Interpersonal Ratio IIA, Weak Pareto, and Extensive Social Preference if and only if it is positively weighted utilitarian.
\end{theorem}

We adapt the proof of Theorem~5 in \citet{Nebel2024} without using Lemma~12. In proving Theorem~5, \citet[p.~1611]{Nebel2024} invokes Lemma~4 to establish Semistrong Pareto. However, \citet[p.~1603]{Nebel2024} states Lemma~4 only for Arrovian social welfare functions. In Step~1, we prove Semistrong Pareto directly for generalized social welfare functions.

\begin{proof}
We proved sufficiency in Proposition~\ref{prop:counter}. To prove necessity, suppose that $f$ satisfies Interpersonal Ratio IIA, Weak Pareto, and Extensive Social Preference. By \citet[Proposition~5]{Nebel2024}, $f$ satisfies Generalized Utility IIA.

\emph{Step 1: Semistrong Pareto.} Take any $R\in\DD$, $U\in\UU_R$, $N\in\PP$, and $x,y\in X^N$, and suppose that $U(x,i)\geq U(y,i)$ for every $i\in N$. We show that $x\suc_R y$. Suppose to the contrary that $y\succp_R x$. By Lemma~\ref{lem:richness}(b), there exist $R'\in\DD$, $U'\in\UU_{R'}$, and $z\in X^N$ such that, for every $i\in N$,
\[
 U'(x,i)=U(x,i),\qquad
 U'(y,i)=U(y,i),\qquad
 U'(z,i)=U(y,i)-1.
\]
By Generalized Utility IIA, $y\succp_{R'}x$. By Extensive Social Preference, $\suc_{R'}$ has an additive real-valued representation $V:X\to\R$. Since $V(y)>V(x)$, there exists a positive integer $m$ such that
\[
 m\bigl(V(y)-V(x)\bigr)\geq V(x)-V(z).
\]
By the additivity of $V$, we obtain
\[
 V(my\circ z)=mV(y)+V(z)
 \geq(m+1)V(x)=V(mx\circ x).
\]
Thus $my\circ z\suc_{R'}mx\circ x$.

On the other hand, for every $i\in N$, \eqref{eq:individual-additivity} implies
\[
 U'(mx\circ x,i)
 =(m+1)U(x,i)
 >(m+1)U(y,i)-1
 =U'(my\circ z,i).
\]
Since $mx\circ x$ and $my\circ z$ both belong to $X^N$, Weak Pareto implies $mx\circ x\succp_{R'}my\circ z$, a contradiction. Therefore $x\suc_R y$. Applying this conclusion to $(x,y)$ and to $(y,x)$, we obtain Pareto Indifference for alternatives with the same population. That is, if $x,y\in X^N$ and $U(x,i)=U(y,i)$ for every $i\in N$, then $x\ind_R y$.

\emph{Step 2: A common ordering of zero-extended distributions.}

Nebel's Theorem 4 now implies Variable-Population Welfarism.  That is, a single ordering of labeled welfare distributions determines the social ranking of alternatives at every profile.  Next, take any $R\in\DD$, $U\in\UU_R$, and $z\in X$ with $U(z,i)=0$ for every $i\in N(z)$.  Then $z\circ z\ind_R z$ by Pareto Indifference.  Since $V_R$ is additive, we have $V_R(z)=0$, and hence $x\circ z\ind_R x$ for any $x\in X$.  This property is Null Critical Levels, as in Nebel's Proposition 8.

By Nebel's Lemma 11, we then obtain Extended Welfarism.  That is, there is an ordering $\suc^*$ on
\[
 \fs=\{u\in\R^{\NN}:\supp(u)\text{ is finite}\},
 \qquad \supp(u)=\{i\in\NN:u_i\ne0\},
\]
such that, for any $R\in\DD$, $U\in\UU_R$, and $x,y\in X$, $x\suc_R y$ if and only if $\bar U(x)\suc^*\bar U(y)$.  Nebel's Theorem 4 and Nebel's Lemma 11 do not use any anonymity condition.

\emph{Step 3: Additive social representation.} Take any $u,v,w\in\fs$ and a population $N\in\PP$ that contains their supports.  By Lemma~\ref{lem:richness}(a), there are $R\in\DD$, $U\in\UU_R$, and $x,y,z\in X^N$ such that $\bar U(x)=u$, $\bar U(y)=v$, and $\bar U(z)=w$. Monotonicity of the social ordering and \eqref{eq:zeroadd} imply
\[
 u\suc^*v\quad\Longleftrightarrow\quad u+w\suc^*v+w.
\]
Next, take any $h,t\in\fs$ with $h\succp^*0$.  In the same way, there are $R\in\DD$, $U\in\UU_R$, and $x,y,z\in X$ such that $\bar U(x)=h$, $\bar U(y)=0$, and $\bar U(z)=t$.  Since $x\succp_Ry$, we have $V_R(x)>V_R(y)$, so there is a positive integer $n$ such that $nV_R(x)+V_R(y)\geq nV_R(y)+V_R(z)$.  Hence $nh\suc^*t$. Together with the equivalence above, this implies the Archimedean Axiom for $(\fs,\suc^*,+)$.  Since $\suc^*$ is an ordering and $+$ is associative, $(\fs,\suc^*,+)$ is an extensive structure.  By Nebel's Proposition 1, there is a function $W:\fs\to\R$ that represents $\suc^*$ and satisfies
\begin{equation}\label{eq:cauchy}
 W(u+v)=W(u)+W(v),\qquad u,v\in\fs.
\end{equation}

\emph{Step 4: Fixed, strictly positive weights.} Let $e_i$ be the $i$th unit vector and $W_i(t)=W(te_i)$.  Since every $u\in\fs$ has finite support, \eqref{eq:cauchy} implies $W(u)=\sum_i W_i(u_i)$, and each $W_i$ is additive.  By Weak Pareto for the population $\{i\}$ and Lemma~\ref{lem:richness}(a), $W_i$ is strictly increasing.  Let $c_i=W_i(1)$.  Then $c_i>W_i(0)=0$, and the additivity of $W_i$ implies $W_i(q)=c_iq$ for every rational number $q$.  Take any real number $t$. For any rational numbers $q$ and $q'$ with $q\leq t\leq q'$, since $W_i$ is increasing, we have $c_iq\leq W_i(t)\leq c_iq'$.  Therefore $W_i(t)=c_it$.  Thus $W(u)=\sum_i c_iu_i$ for every $u\in\fs$, where $c_i>0$ for every $i$.  Therefore, for any $R\in\DD$, $U\in\UU_R$, and $x,y\in X$, we have
\[
 x\suc_R y
 \iff \bar U(x)\suc^*\bar U(y)
 \iff \sum_{i\in N(x)}c_iU(x,i)\geq\sum_{j\in N(y)}c_jU(y,j).
\]
This proves \eqref{eq:weighted}.
\end{proof}

By Theorem~\ref{thm:weighted} and Proposition~\ref{prop:counter}, a generalized social welfare function satisfies the axioms of Nebel's Theorem 5 if and only if it is positively weighted utilitarian.

\subsection{Pairwise anonymity and classical utilitarianism}\label{sec:repair}

When comparing $x$ and $y$, we now require a single permutation to match utilities only at $x$ and $y$.

\par\nobreak\noindent\textbf{Pairwise Fixed-Population Utility Anonymity.} For any $N\in\PP$, $x,y\in X^N$, $R,R'\in\DD$, $U\in\UU_R$, and $U'\in\UU_{R'}$, if a permutation $\sigma:N\to N$ satisfies
\begin{equation}\label{eq:pair} 
U(x,i)=U'(x,\sigma(i)),\qquad 
U(y,i)=U'(y,\sigma(i))\qquad(i\in N),
\end{equation}
then $x\suc_R y$ if and only if $x\suc_{R'}y$.

Any permutation that satisfies \eqref{eq:global} also satisfies \eqref{eq:pair} for any $x,y\in X^N$. Thus any rule that satisfies Pairwise Fixed-Population Utility Anonymity also satisfies Global Fixed-Population Utility Anonymity.

\begin{theorem}\label{thm:equal}
On $\DD$, a generalized social welfare function satisfies Interpersonal Ratio IIA, Weak Pareto, Extensive Social Preference, and Pairwise Fixed-Population Utility Anonymity if and only if it is classical utilitarian.
\end{theorem}
\begin{proof}
By Theorem~\ref{thm:weighted}, we need only show that a positively weighted utilitarian rule satisfies Pairwise Fixed-Population Utility Anonymity if and only if all weights are equal.

Suppose $c_i>c_j$ for some $i,j\in\NN$. Choose distinct atoms $a_i,b_i\in A_i$ and distinct atoms $a_j,b_j\in A_j$. Set $x=a_i\circ a_j$ and $y=b_i\circ b_j$. By Lemma~\ref{lem:richness}(a), we can choose $R,R'\in\DD$ and representations $U\in\UU_R$ and $U'\in\UU_{R'}$ with the following utilities.
\[
\begin{array}{c@{\qquad}cc@{\qquad}cc}
   & (x,i) & (x,j) & (y,i) & (y,j) \\
 U & 1 & 0 & 0 & 1 \\
 U'& 0 & 1 & 1 & 0
\end{array}
\]
By \eqref{eq:weighted}, society strictly prefers $x$ to $y$ at $R$ and $y$ to $x$ at $R'$. If we exchange $i$ and $j$ at both $x$ and $y$, we match the utilities in the two rows as in \eqref{eq:pair}. The rule therefore violates Pairwise Fixed-Population Utility Anonymity.

Conversely, if all weights are equal, society ranks alternatives by total utility. When we permute utilities as in \eqref{eq:pair}, we preserve total utility at both $x$ and $y$. Society therefore ranks $x$ and $y$ in the same way at $R$ and $R'$.
\end{proof}

\end{document}